\documentclass[conference]{IEEEtran}
\IEEEoverridecommandlockouts

\usepackage{cite}
\usepackage{amsmath,amssymb,amsfonts}
\usepackage{algorithmic}
\usepackage{graphicx}
\usepackage{textcomp}
\usepackage{xcolor}
\usepackage{graphicx} 
\usepackage{amsmath} 
\usepackage{amsxtra} 
\usepackage{amssymb} 
\usepackage{amsthm} 
\usepackage{latexsym} 
\usepackage{setspace} 
\usepackage{nomencl} 
\usepackage[margin=0.65in]{geometry} 
\usepackage[titles]{tocloft} 
\usepackage{booktabs}
\usepackage{subcaption}
\usepackage[colorlinks=true, linkcolor=black, citecolor=black, urlcolor=black]{hyperref}
\usepackage{array}
\usepackage{multirow}

\definecolor{darkblue}{rgb}{0,0,0.8}

\def\BibTeX{{\rm B\kern-.05em{\sc i\kern-.025em b}\kern-.08em
    T\kern-.1667em\lower.7ex\hbox{E}\kern-.125emX}}
\begin{document}

\title{Scalable Deterministic and Agentic Investigation of FAERS Pharmacovigilance Safety Signals in Hematologic Cancers}

\author{Hossein Sholehrasa\textsuperscript{1,2,$\dagger$}, 
Xuan Xu\textsuperscript{1,3,$\dagger$}\thanks{$\dagger$These authors contributed equally.}, 
Shahzad Raza\textsuperscript{4}, 
Doina Caragea\textsuperscript{2}, 
Muhammad Talha Shaukat\textsuperscript{1},\\
Faiz Anwer\textsuperscript{3},
Majid Jaberi-Douraki\textsuperscript{1,5,*}\thanks{*Corresponding Author: jaberi@k-state.edu}\\\\
\textsuperscript{1}1DATA Consortium and FARAD Program, Kansas State University, Olathe, KS, USA\\
\textsuperscript{2}Department of Computer Science, Kansas State University, Manhattan, KS, USA\\
\textsuperscript{3}Department of Statistics, Kansas State University, Manhattan, KS, USA\\
\textsuperscript{4}Cleveland Clinic Lerner College of Medicine, Case Western Reserve University, Cleveland, OH, USA\\
\textsuperscript{5}Department of Mathematics, Kansas State University, Manhattan, KS, USA\\

\vspace{-2em}
}

\maketitle

\begin{abstract}
The FDA Adverse Event Reporting System (FAERS) enables
large-scale post-marketing safety surveillance, but
conventional disproportionality methods generate thousands
of candidate drug--event associations that require further
scientific investigation. We present a scalable framework
combining deterministic signal detection, multidimensional
evidence profiling, and agentic investigation with external
scientific evidence. Approximately 20.7 million FAERS
reports were processed using a Parquet--DuckDB analytical
architecture. Stage~1 identifies candidate associations
using reporting odds ratio (ROR), proportional reporting
ratio (PRR), and Empirical Bayes Geometric Mean (EBGM).
Stage~2 systematically examines six complementary
dimensions: temporal reporting, therapeutic-class
consistency, disease context, comedications, patient
severity, and FDA labeling. Stage~3 employs two
coordinated LLM agents to integrate these findings into
structured scientific interpretations and assess external
evidence from PubMed and ClinicalTrials.gov, supported
by deterministic validation and targeted self-correction.
Evaluated across myeloma, leukemia, and lymphoma,
the framework investigated 5,223 candidate signals,
of which 5,220 (99.9\%) completed investigation and
passed automated validation. External scientific evidence
supported 41.3--43.5\% of core drug--event associations,
while 42.4--46.2\% of signals received support for at
least one contextual evidence component. External support
showed negligible correlation with disproportionality
strength, highlighting information
not captured by statistical screening alone. A
cross-model comparison further revealed greater
consistency in core association assessments than in
individual evidence components. These findings demonstrate
the feasibility of extending large-scale statistical
signal detection into reproducible, evidence-grounded
agentic investigation, providing complementary scientific
context for subsequent pharmacovigilance review. Code is available at: \href{https://github.com/hosseinsholehrasa/FAERS-Agentic-Investigation}{\textcolor{darkblue}{https://github.com/hosseinsholehrasa/FAERS-Agentic-Investigation}}
\end{abstract}
 
 
\section{Introduction}

The FDA Adverse Event Reporting System (FAERS) is a major resource for post-marketing drug-safety surveillance, providing large-scale real-world evidence on reported drug exposures, adverse events, indications, patient characteristics, and clinical outcomes. As FAERS continues to grow, however, extracting actionable safety evidence from it becomes increasingly challenging \cite{xu2021data}. Millions of heterogeneous and nested records must be cleaned, organized, queried, and analyzed efficiently, while the data themselves contain high-cardinality variables, incomplete fields, inconsistent representations, and substantial real-world noise. Similar challenges have been reported across other veterinary pharmacovigilance domains within openFDA \cite{sholehrasa2025predictive}. Consequently, large-scale pharmacovigilance is not only a statistical problem, but also a big-data systems problem requiring efficient data organization, scalable computation, and reproducible analytical workflows \cite{ampadi2026automated}.

These challenges become more pronounced in clinically heterogeneous settings such as hematologic malignancies. Drugs used within the same disease may belong to different therapeutic classes, act on distinct biological targets, and exhibit substantially different safety profiles. At the same time, reported adverse events may be influenced by the underlying malignancy, combination therapies, co-medications, disease severity, and patient characteristics. For example, recent analyses of bispecific antibodies in multiple myeloma (myeloma) have demonstrated distinct adverse-event patterns across therapeutic targets and individual agents \cite{golmohammadi2025comprehensive}. Myeloma, acute myeloid leukemia (leukemia), and B-cell non-Hodgkin lymphoma (lymphoma) therefore provide clinically important and heterogeneous settings in which detected drug--event associations require interpretation beyond their statistical strength alone.

Classical disproportionality methods, including the reporting odds ratio (ROR), proportional reporting ratio (PRR), and Empirical Bayes Geometric Mean (EBGM), provide computationally efficient mechanisms for screening large spontaneous-report databases and identifying drug--event associations reported more frequently than expected \cite{har13,cut24,fus24b}. However, these methods primarily answer the question of \emph{whether an association is statistically disproportionate}; they do not determine \emph{why the association appears, whether it persists across time and clinical contexts, or how the detected associations relate to broader
clinical and scientific evidence}. A strong disproportionality signal may reflect a true drug-related safety concern, but it may also arise from disease context, therapeutic-class effects, co-medications, sparse reporting, reporting biases, or other characteristics of spontaneous-report data \cite{cut24,fus24b}. Disproportionality measures therefore remain hypothesis-generating rather than causal evidence.

This creates a critical research gap between \emph{large-scale
signal detection} and \emph{systematic scientific investigation}.
Although disproportionality methods efficiently identify
candidate drug--event associations, interpreting these signals
requires integrating heterogeneous clinical and contextual
evidence with external scientific knowledge. Such investigations
are difficult to standardize and scale, particularly when
thousands of signals require consistent interpretation,
external evidence assessment, and verifiable scientific findings.

To address this gap, we propose a three-stage framework combining
deterministic analysis with agentic scientific investigation.
Stage~1 identifies candidate associations using ROR, PRR, and EBGM.
Stage~2 systematically characterizes each signal using six
complementary deterministic tools covering temporal reporting,
therapeutic-class consistency, disease context, comedications,
patient severity, and FDA labeling. Stage~3 employs two coordinated
LLM agents to integrate these findings into structured scientific
interpretations and assess their external support using PubMed
and ClinicalTrials.gov. Deterministic validation and targeted
self-correction improve numerical consistency and evidence
traceability, enabling scalable, reproducible, and
evidence-grounded investigation beyond statistical signal
detection.

The main contributions of this study are:

\begin{itemize}

\item We develop a scalable pharmacovigilance framework
combining Parquet-backed DuckDB analytics with deterministic
signal detection and standardized six-dimensional evidence
profiling over approximately 20.7 million FAERS reports.

\item We introduce an evidence-grounded two-agent investigation
workflow that integrates statistical and contextual FAERS
findings with external biomedical literature and clinical-trial
evidence, providing structured scientific interpretations,
component-level support assessments, and evidence-gap
identification.

\item We incorporate deterministic validation and targeted
self-correction to enforce numerical consistency, evidence
traceability, and structured outputs throughout the
agentic investigation process.

\item We conduct a large-scale evaluation across three
hematologic malignancy cohorts, covering 5,223 candidate
signals, and examine investigation reliability, cross-model
consistency, external evidence support, complementarity
with disproportionality strength, and computational
scalability.

\end{itemize}

\section{Related Work}
\label{sec:related}

\subsection{Classical Disproportionality Analysis and Reference Standards}

Prior studies have compared major FAERS signal-detection methods, including the Multi-item Gamma Poisson Shrinker (MGPS), PRR, ROR, and logistic-regression approaches, against established reference standards, showing that performance varies across outcome classes and that lower-bound estimates may outperform point estimates \cite{har13}. Time-indexed standards based on subsequent FDA label changes have further enabled prospective and lead-time evaluation of detected signals \cite{har14}, while READUS-PV has emphasized transparent reporting of database coverage, case definitions, duplicate handling, statistical thresholds, and external validation \cite{fus24b,fus24c}. Despite their utility for signal generation, disproportionality statistics alone do not establish clinical relevance, as elevated ROR, PRR, or EBGM values may reflect sparse reporting, disease context, co-medication effects, treatment-class patterns, or other reporting biases and should therefore be interpreted as hypothesis-generating rather than causal evidence \cite{cut24,fus24b}. Accordingly, our framework uses ROR, PRR, and EBGM for Stage~1 signal detection, followed by multidimensional evidence profiling and agentic scientific investigation to characterize associations beyond statistical disproportionality.

\subsection{Data Engineering for Large-Scale FAERS Analysis}

Prior pharmacovigilance systems have transformed raw FAERS data into structured, analysis-ready resources to support large-scale signal detection. AEOLUS introduced a curated and standardized adverse-event repository \cite{ban16}, while subsequent studies developed standardized representations of spontaneous-reporting data and integrated FAERS with MedDRA, drug classifications, and other reference sources in relational database systems \cite{kha22,xu2021data}. These efforts demonstrate the value of structured data management for reproducible pharmacovigilance analysis. However, fully materializing large and highly nested FAERS records into conventional relational tables can impose substantial storage and preprocessing overhead. In this work, we instead normalize OpenFDA event data into compressed Parquet datasets and expose them through Parquet-backed DuckDB views, while materializing only smaller reference datasets. This architecture preserves relational SQL access for disproportionality analysis and deterministic evidence retrieval while avoiding an additional materialized copy of the underlying event corpus.

\subsection{Multidimensional Evidence Integration and Agentic Investigation}

Beyond disproportionality screening, prior pharmacovigilance studies have demonstrated the value of integrating complementary evidence for assessing drug--event associations. Cross-source approaches have combined spontaneous reports with electronic health records, biomedical literature, product labels, and other real-world evidence to improve signal assessment, ranking, and interpretation while preserving evidence provenance \cite{har13b,xu14,xia18,boy17}. Related work has also incorporated clinically interpretable evidence, including labeling and literature support, to distinguish known from potentially novel adverse events \cite{yu20}. However, integrating heterogeneous evidence into consistent, source-grounded scientific interpretations remains challenging when investigating thousands of candidate signals.

Building on these foundations, our framework combines six deterministic evidence analyses with a two-agent LLM workflow. The first agent integrates statistical and contextual findings into structured scientific interpretations, while the second evaluates their external scientific support using PubMed and ClinicalTrials.gov. Unlike approaches focused primarily on signal ranking, the framework independently assesses the core drug--event association and each contextual evidence dimension, identifying relevant scientific support and evidence gaps. Structured evidence references, deterministic validation, and targeted self-correction further support the traceability and consistency of agent-generated investigations.

\subsection{Temporal Reproducibility and Generalizability of Safety Signals}

Temporal evaluation complements cross-sectional disproportionality analysis by assessing whether detected signals persist or evolve as reports accumulate. Prior studies have evaluated historical FAERS signals against subsequent regulatory evidence, investigated factors affecting time to detection, combined change-point analysis with disproportionality statistics, and measured persistence across successive FAERS releases \cite{har14,has15,tri18,mar26}. Such temporal persistence reflects reproducibility within the spontaneous-reporting system rather than causality. Generalizability further requires that analytical and investigation procedures operate consistently across heterogeneous clinical settings. Accordingly, our framework applies identical signal-detection criteria, six-tool evidence profiling, and agentic investigation procedures across myeloma, leukemia, and lymphoma, enabling evaluation of cross-cohort consistency, external evidence support, and computational scalability without disease-specific threshold retuning.

Taken together, prior research establishes the importance of scalable FAERS processing, multidimensional evidence integration, and temporal analysis for pharmacovigilance. Our work extends these foundations by combining deterministic evidence generation with evidence-grounded agentic investigation, external scientific assessment, and validation-guided self-correction to support systematic investigation of drug--event associations beyond statistical signal detection.

\section{Data Preparation}
\label{sec:dataprep}

\subsection{FAERS Data Acquisition}

All source data were retrieved from the official OpenFDA download manifest \cite{openFDA}. We acquired seven Human Drug resources, including adverse events, structured product labels, the National Drug Code (NDC) directory, Drugs@FDA, drug shortages, enforcement actions, and the Orange Book. The adverse-event corpus contains approximately 20.7 million reports distributed across 1{,}767 source partitions covering 2004Q1 through 2026Q2, together with approximately 46{,}000 predominantly pre-2004 legacy reports. These reports contain patient demographics, clinical outcomes, drug information, and adverse reactions coded using MedDRA. The source data are distributed as compressed JSON partitions following the openFDA schema. Each partition was downloaded, decompressed, and converted into Zstandard-compressed Parquet using a consistent processing pipeline. The conversion preserves the source information, including nested patient and drug-related data, while providing a columnar storage format for subsequent processing. The resulting Parquet datasets serve as the source layer for the analytical warehouse.

\subsection{Relational Event Core and Analytical Warehouse}

To support large-scale analysis, the nested FAERS event records were decomposed into four normalized Parquet datasets, exposed in DuckDB as Parquet-backed views rather than fully materialized database tables. Unlike prior FAERS studies that materialized processed data into relational tables \cite{kha22,ban16}, this architecture separates physical data storage from logical query access, avoiding an additional database copy of the expanded event records.

The report-level dataset contains report metadata and derived \texttt{report\_id} and \texttt{report\_year} fields. The patient-level dataset includes demographic attributes such as age, sex, and weight. The drug-level dataset contains one row per reported drug, including indication, dosage, administration route, and treatment dates. Similarly, the reaction-level dataset contains one row per reported adverse reaction, including the MedDRA reaction term and associated information. Complete patient, drug, and reaction JSON objects are retained alongside the extracted fields to preserve the original information. All four datasets share \texttt{report\_id}, enabling report-level linkage and SQL-based analysis without repeatedly parsing the original nested event records. The resulting datasets contain approximately 20.7 million report rows, 20.7 million patient rows, 77.0 million drug rows, and 62.1 million reaction rows, respectively. 

The DuckDB warehouse is organized into two primary schemas. The \texttt{raw} schema exposes the source-derived Parquet datasets, while the \texttt{core} schema provides analysis-ready event views and materialized reference tables. Smaller reference datasets, including product labels, NDC, Drugs@FDA, shortages, enforcement records, the Orange Book, and MedDRA, are stored as DuckDB tables. The MedDRA reference data provide access to PT, LLT, HLT, and SOC relationships through terminology and hierarchy mappings. By combining normalized Parquet storage with DuckDB views, the warehouse supports scalable and reusable SQL-based analysis for downstream signal detection and evidence-based investigation.

\subsection{Disease Cohort and Drug Construction}

Three hematologic malignancy cohorts, myeloma, leukemia, and
lymphoma, were constructed independently from the FAERS \texttt{drugindication} field using predefined disease-specific vocabularies of 13, 9, and 30 terms, respectively. Relevant disease-status terms, including remission, refractory, recurrent, and progressive disease, were retained, while unrelated indications were excluded and all cohort terms were verified against observed FAERS values. Drug names were standardized across generic and brand names and grouped by treatment class, yielding 17 target drugs for myeloma, 10 for leukemia, and 14 for lymphoma. These drug sets covered major treatment classes, including immunomodulatory drugs (IMiDs) and proteasome inhibitors in myeloma, FLT3 and IDH inhibitors in leukemia, and monoclonal antibodies, CAR-T therapies, and bispecific antibodies in lymphoma. The resulting cohorts contained 492{,}236, 39{,}323, and 81{,}884 reports, providing the disease-specific report volumes and event diversity used in subsequent signal analyses.

\subsection{Reaction Filtering and Report Deduplication}

FAERS reaction fields may contain disease-related, diagnostic, procedural, and monitoring terms in addition to adverse events. To focus the analysis on clinically relevant safety signals, we applied cohort-specific filtering based on predefined disease and disease-status vocabularies. Reaction terms directly matching these vocabularies were excluded, together with selected administrative, procedural, diagnostic, and monitoring terms. The MedDRA hierarchy covers 90.3\% of distinct reaction terms in the full FAERS dataset and 93.3\%, 95.5\%, and 94.7\% in myeloma, leukemia, and lymphoma cohorts, respectively. After filtering, 90.2\%, 85.4\%, and 88.6\% of reaction records were retained, respectively. At the candidate-signal level, we additionally applied a MedDRA SOC filter, excluding predefined SOCs associated with procedural, administrative, or out-of-scope event categories, as well as reaction terms lacking a primary SOC mapping.

To reduce duplicate reporting, we implemented a identifier-based deduplication procedure across the FAERS dataset. Reports sharing manufacturer case identifiers \texttt{companynumb} or explicit duplicate-report references \texttt{reportduplicate} were linked into candidate case groups. Groups were merged only when predefined identifier, demographic-consistency, and group-size criteria were satisfied. For each accepted group, the most recent report was selected as the representative based on receipt date and report version.

\section{Methods}
\label{sec:methods}

\subsection{Stage 1: Statistical Signal Detection}
\label{sec:division}
Stage 1 identifies candidate drug--event associations using complementary disproportionality measures and uncertainty-based screening criteria for subsequent evidence-based investigation. Screening is restricted to the target drugs defined for each disease cohort. For target drug $i$, a report is considered exposed
when the drug is reported with an indication matching the corresponding
cohort definition. For each retained reaction $j$ co-reported in these
exposed reports, the following $2\times2$ contingency table is constructed:

\begin{center}
\footnotesize
\setlength{\tabcolsep}{4pt}
\begin{tabular}{p{2.8cm} c c}
\toprule
& Reaction $j$ reported & Reaction $j$ not reported \\
\midrule
Drug $i$ reported with a cohort indication & $a$ & $b$ \\
All other FAERS reports & $c$ & $d$ \\
\bottomrule
\end{tabular}
\end{center}

\noindent
All counts are based on deduplicated FAERS reports. Here, $a+b$ represents the number of cohort-qualified reports containing drug $i$, $a+c$ represents the total number of reports containing reaction $j$ in the full FAERS dataset, and $a+b+c+d$ represents the total number of deduplicated reports. The indication restriction applies only to the exposed group, while the comparator includes all remaining FAERS reports. Thus, the disease cohort determines which drug--event pairs are evaluated, whereas disproportionality is estimated against the overall FAERS reporting background.

\textbf{ROR and PRR.}
We first calculated the ROR and PRR. To address sparse or zero cell counts, a continuity correction of 0.5 was added to each cell of the \(2\times2\) contingency table before computing both measures \cite{Higgins2024}. The corrected ROR and PRR were calculated as
\[
\mathrm{ROR} =
\frac{(a+0.5)(d+0.5)}
     {(b+0.5)(c+0.5)}, 
\]
\[
\mathrm{PRR} =
\frac{(a+0.5)/(a+b+1)}
     {(c+0.5)/(c+d+1)} .
\]

The 95\% confidence interval for the ROR was calculated on the log scale. The standard error of $\log(\mathrm{ROR})$ was estimated as,
\[
\widehat{\mathrm{SE}}\!\left[\log(\mathrm{ROR})\right]
=
\sqrt{
\tfrac{1}{a+0.5}
+\tfrac{1}{b+0.5}
+\tfrac{1}{c+0.5}
+\tfrac{1}{d+0.5}
}\,.
\]

The lower bound of the 95\% confidence interval was then obtained as
\[
\mathrm{ROR}_{\mathrm{lower}}
=
\exp\!\left[
\log(\mathrm{ROR})
-1.96\,\widehat{\mathrm{SE}}
\right].
\]

PRR was used as a complementary descriptive measure of disproportionality, while candidate selection was based on the lower 95\% confidence bound of the ROR.

\textbf{EBGM.}
To obtain more stable estimates for rare drug--event combinations, we additionally calculated the Empirical Bayes Geometric Mean (EBGM) using the Gamma--Poisson Shrinker framework \cite{dumouchel1999bayesian}.

Under the assumption that reporting of drug $i$ and reaction $j$ is
independent, the expected number of co-reported cases is
\[
E_{ij}
=
\frac{(a+b)(a+c)}{a+b+c+d}.
\]

Let $N_{ij}=a$ denote the observed count for drug $i$ and reaction $j$. Following the Gamma--Poisson Shrinker framework, $N_{ij}$ is assumed to follow a Poisson distribution
with mean $\mu_{ij}$, and the latent relative reporting rate is defined as $\lambda_{ij}=\mu_{ij}/E_{ij}$.

Rather than treating the $\lambda_{ij}$ values as unrelated quantities, they are assumed to arise from a common prior distribution consisting of
a mixture of two Gamma distributions. For notational simplicity, the
subscripts $i,j$ are omitted in the following derivation, so that $N$,
$E$, and $\lambda$ refer to the observed count, expected count, and latent
relative reporting rate for a given drug--reaction pair. The prior
probability density of $\lambda$ is assumed to be a two-component Gamma
mixture,

\[
\begin{split}
\pi(\lambda;\alpha_1,\beta_1,\alpha_2,\beta_2,P)
&=
P\,\Gamma(\lambda;\alpha_1,\beta_1) \\
&\quad+
(1-P)\,\Gamma(\lambda;\alpha_2,\beta_2),
\end{split}
\]

where $\Gamma(\lambda;\alpha,\beta)$ denotes a Gamma density with shape $\alpha$ and rate $\beta$, and $P$ is the mixture weight. The five mixture parameters $(\alpha_1,\beta_1,\alpha_2,\beta_2,P)$ are estimated separately for each cohort by maximum likelihood over all combinations of target drugs and cohort reaction terms, including zero-count pairs, without left-truncation. The minimum count threshold $N\geq3$ is applied subsequently during candidate screening.

Given $N$ and $E$, the posterior distribution of $\lambda$ remains a
two-component Gamma mixture with component parameters
$(\alpha_k+N,\beta_k+E)$ and posterior weights
$w_k=\Pr(k\mid N,E)$, where $w_k$ denotes the posterior
probability of component $k$ given the observed and expected counts. The EBGM is defined as the posterior geometric mean of the relative reporting rate,

\[
\mathrm{EBGM}
=
\exp\!\left\{
\mathbb{E}
\left[
\log\lambda\mid N,E
\right]
\right\}.
\]

The posterior expectation of $\log\lambda$ is

\[
\begin{split}
\mathbb{E}\!\left[\log\lambda\mid N,E\right]
&=
\sum_{k=1}^{2}
w_k
\left[
\psi(\alpha_k+N)
\right. \\
&\quad\left.
-\log(\beta_k+E)
\right].
\end{split}
\]

where $\psi(\cdot)$ denotes the digamma function. The corresponding
$\mathrm{EBGM}_{05}$ is defined as the 5th percentile of the posterior
distribution of $\lambda$ and is obtained numerically from its cumulative
distribution function.

Candidate selection is performed using a fixed rule specified before
inspection of the study results:
\begin{equation}
a \geq 3
\;\wedge\;
\mathrm{ROR}_{\mathrm{lower}} > 1
\;\wedge\;
\mathrm{EBGM}_{05} > 2.
\label{eq:filter}
\end{equation}

The thresholds in Eq.~\ref{eq:filter} were predefined and not adjusted based on the observed results. The minimum case-count and ROR criteria follow established frequentist signal-detection practices, combining a minimum report count with a lower 95\% confidence bound above one \cite{eva01,vpb02,cut24}. The additional requirement $\mathrm{EBGM}_{05}>2$ follows empirical Bayes signal-detection practice \cite{sza02}, favoring associations that remain elevated after accounting for shrinkage and posterior uncertainty. Together, these criteria identify statistically supported candidate signals for subsequent evidence-based investigation.

\subsection{Stage 2: Deterministic Six-Tool Investigation}
\label{sec:tools}

Each candidate signal retained after Stage~1 is evaluated using six complementary deterministic tools implemented in SQL and Python. These tools characterize temporal reporting, drug-class associations, disease context, comedications, patient severity, and known safety information. Their structured outputs enable reproducible analyses of individual signals, aggregate evidence patterns, and relationships across drugs and reactions. They also support Stage~3, where two LLM agents integrate the findings and investigate related clinical evidence from PubMed and ClinicalTrials.gov.

\textbf{(1) Temporal persistence: Does the drug--event association persist across reporting years, and how does its reporting pattern change over time?}

For drug $i$ and reaction $j$, the tool calculates annual drug-exposed report counts $n_{iy}$ and drug--event report counts $n_{ijy}$. Temporal persistence is defined as
\[
P_{ij}=\frac{|{y:n_{ijy}>0}|}{|{y:n_{iy}>0}|},
\]
considering only years with a minimum number of drug reports to reduce sparse-data effects. For signals with sufficient reporting history, temporal trends are assessed by comparing drug--event reporting proportions between the earlier and later halves of the observation period. The ratio of later to earlier reporting proportions determines the trend: INCREASING when above 1.5, DECREASING when below 0.67, and STABLE otherwise. The tool outputs annual report counts and proportions, persistence, trend classifications, and data-availability or low-count warnings.

\textbf{(2) Drug-class consistency: Do other target drugs in the same therapeutic class show the same event?} For each candidate drug--event pair, the tool evaluates other target drugs within the same predefined therapeutic class to determine whether the association is also observed among related agents. For each classmate, drug-exposed and drug--event report counts are obtained, and disproportionality is assessed using the minimum case-count and ROR lower-bound criteria: $a \geq 3 \quad \text{and} \quad \mathrm{ROR}_{\mathrm{lower}}>1$. Class consistency is quantified as the proportion of evaluable classmates meeting both criteria, together with the number of supporting drugs and the fraction of classmates that can be evaluated. Classmates with insufficient reporting evidence are distinguished from those that do not meet the support criteria. The tool outputs classmate-specific report counts, ROR estimates and confidence bounds, support status, and data-availability indicators. These results help distinguish drug-specific reporting patterns from associations shared across a therapeutic class.

\textbf{(3) Disease-context specificity: Is advanced disease more frequently documented in drug--event reports than in reports without the event?} The tool uses cohort-specific disease-status terminology to identify reports documenting refractory, recurrent, or progressive disease, collectively defined as advanced disease. For each drug--event pair, it compares reports containing both the drug and event (cases) with reports containing the same drug but not the event (non-cases). The advanced-disease documentation rate is calculated as the proportion of reports explicitly documenting advanced disease within each group. The tool calculates the difference and ratio between case and non-case rates to characterize their relative reporting patterns. This measures advanced disease documented in the report, not patients’ underlying disease severity. The outputs include advanced-disease report counts, documentation rates, their differences and ratios, and disease-status coverage for both groups, along with data-availability and low-count warnings.

\textbf{(4) Co-medication dependency: Are other medications more frequently reported alongside the drug--event association?}
For each candidate drug--event pair, the tool identifies the most frequently co-reported medications other than the target drug. It compares their prevalence in reports containing both the drug and event (cases) with reports containing the target drug but not the event (non-cases). For each co-medication, prevalence is calculated as the proportion of reports containing that medication within each group. The tool calculates the difference and ratio between case and non-case prevalence to identify medications disproportionately represented among cases. The outputs include co-medication names, report counts, prevalence proportions, differences and ratios, and low-count warnings. The tool also compares the overall prevalence of any recorded co-medication between cases and non-cases. These measures characterize co-medication reporting patterns and potential treatment-context effects.

\textbf{(5) Patient and severity profile: How clinically serious are the reported cases, and what patient characteristics accompany them?} 
For each candidate drug--event pair, the tool summarizes patient characteristics and report-level seriousness outcomes, including serious reports, death, and hospitalization. The proportions of these outcomes are calculated among reports containing both the drug and event (cases) and compared with reports containing the same drug but not the event (non-cases). Differences in outcome proportions between the two groups are calculated to characterize whether serious outcomes are more frequently reported among cases. The outputs include seriousness, death, and hospitalization counts and proportions, their case--non-case differences, and patient demographics, including sex distribution and the proportion aged 65 years or older. Data-availability indicators describe missing demographic and seriousness information.

\textbf{(6) Known-safety status: Is the adverse event already documented in the drug's FDA labeling?}

For each candidate drug--event pair, the tool examines the latest applicable FDA labeling records across six sections: \texttt{adverse\_reactions}, \texttt{boxed\_warning}, \texttt{warnings\_and\_cautions}, \texttt{warnings}, \texttt{contraindications}, and \texttt{drug\_interactions}. Matching uses the full MedDRA reaction term, its LLTs, and selected clinically related expressions, with text normalization to account for spelling and formatting variations. The tool distinguishes EXACT, MEDDRA\_LLT, and RELATED terminology matches, while identifying potentially misleading contexts such as negation or mentions outside adverse-reaction descriptions. The outputs include matching status, label sections, supporting text excerpts, match types, and data-availability indicators. When no corresponding terminology is identified, the tool reports NOT\_IDENTIFIED, while unavailable labeling data are distinguished separately. These findings characterize documented or related safety terminology.

\subsection{Stage 3: Agentic Investigation and External Evidence Corroboration}

Stage~3 employs a stateful two-agent framework orchestrated using LangGraph to systematically investigate candidate drug--event associations by integrating FAERS-derived findings with external biomedical evidence.

\textbf{Workflow Orchestration: }
LangGraph coordinates agent execution, shared state, evidence exchange, and validation-driven revisions through a predefined workflow in which each candidate signal is investigated independently. The workflow maintains intermediate findings, evidence sources, and validation outcomes while coordinating agent interactions and conditional revisions. A compact, source-linked evidence catalog is constructed using \texttt{E} identifiers for FAERS-derived evidence, \texttt{P} for PubMed, and \texttt{C} for ClinicalTrials.gov, ensuring traceable and verifiable agent-generated assessments.

\textbf{Agent 1: Integrated Signal Analysis: }
The first agent receives the statistical measurements from Stage~1 and the six evidence profiles generated in Stage~2. The agent produces structured findings describing the statistical association, temporal reporting patterns, drug-class consistency, disease context, co-medication patterns, patient seriousness, and known safety information. Each finding incorporates relevant numerical measurements, named drugs, comparative observations, and available-data limitations. Each finding cites its corresponding \texttt{E} evidence identifiers. The resulting integrated findings are passed to the second agent for external assessment.

\textbf{Agent 2: External Scientific Evidence Investigation: }
The second agent investigates the integrated findings using scientific evidence retrieved through the PubMed and ClinicalTrials.gov APIs. Retrieval incorporates drug names and recognized aliases, together with MedDRA reaction terminology and related expressions. PubMed searches retrieve publication metadata and available abstracts, while ClinicalTrials.gov searches retrieve relevant studies, interventions, treatment-arm information, and reported adverse-event results when available. Retrieved records are organized into source-linked evidence entries containing publication identifiers, relevant text, and available clinical-trial safety information. The agent evaluates seven aspects of each investigation: the core drug--event association and the six individual tool components.

Each assessment is classified into one of three categories based on the availability and relevance of external scientific evidence: \texttt{SUPPORTED} indicates that external evidence corroborates the finding or a relevant aspect of its clinical interpretation; \texttt{NOT\_EVALUABLE} indicates that external records were retrieved but provide insufficient or unsuitable evidence for meaningful assessment; and \texttt{NOT\_FOUND} indicates that no relevant external evidence was identified. For each assessment, the agent generates an evidence-based rationale, identifies supporting publications or clinical trials, and describes remaining evidence gaps.

\textbf{Research Memory and Data Management: }
The framework incorporates two complementary memory mechanisms to support stateful investigation and persistent research knowledge. Short-term memory is maintained through LangGraph's execution state, which retains candidate signal information, retrieved evidence, intermediate agent findings, validation feedback, and execution history throughout an investigation. SQLite-backed checkpointing persists this state, enabling interrupted workflows to resume without restarting completed steps. Long-term research memory is implemented using DuckDB, which stores completed investigations, source evidence, structured agent findings, validation outcomes, and expert-review records. Each investigation is associated with a unique identifier and version information to support traceability. A separate SQLite cache stores PubMed and ClinicalTrials.gov API responses and retrieval snapshots, reducing redundant external requests while preserving the evidence used during investigation. 

\textbf{Validation-Guided Self-Correction:}
The framework incorporates a deterministic validation and feedback mechanism to improve the reliability of agent-generated investigations. Both agents produce structured outputs following predefined Pydantic schemas, which are verified using Python for schema compliance, numerical consistency, evidence identifier validity, and citation accuracy. External assessments are additionally checked to ensure that supporting evidence originates from PubMed or ClinicalTrials.gov rather than the FAERS findings under evaluation.

Validation operates at the individual-finding level, preserving accepted findings while identifying unsupported statements, numerical inconsistencies, or invalid citations. When errors are detected, the corresponding agent receives targeted feedback and is prompted to revise or withdraw only the rejected findings. Revised outputs undergo further validation, forming a feedback-driven self-correction loop. The framework produces structured, signal-level reports containing validated integrated findings, seven external evidence assessments, supporting references, evidence gaps, and validation outcomes, while separately recording unresolved errors for subsequent analysis.

\section{Experimental Setup}
\label{sec:setup}

Experiments were conducted on a shared computing system equipped with two 32-core AMD EPYC 9335 processors, 376~GiB of RAM, two NVIDIA RTX PRO 6000 GPUs, and a network-attached Ceph parallel filesystem. The framework was implemented using Python 3.12.3, DuckDB 1.5.5, LangGraph 1.2.11, and SQLite 3.45.1.

The agentic framework was evaluated using \texttt{GPT-6-Luna} through the OpenAI API via LiteLLM and locally deployed \texttt{Qwen3.5-9B} and \texttt{Qwen3.5-4B} models through Ollama. Both agents used the same LLM within each experiment. All models were configured with a temperature of zero, disabled reasoning or thinking, and a maximum of 8,192 output tokens per call. Model outputs were generated using JSON-schema-constrained decoding. The workflow allowed a maximum of six LLM calls and 60,000 total input and output tokens per signal, with one revision attempt per agent, a 120-second timeout per call, and a maximum prompt length of 90,000 characters. Each agent initially generated a structured investigation, with subsequent calls reserved for correcting invalid outputs or findings. External retrieval was limited to five PubMed articles and five ClinicalTrials.gov studies per signal, without a publication-date cutoff.

\section{Results \& Discussion}
\label{sec:results}

\subsection{Storage and Query Performance}

Table~\ref{tab:storage-query-performance} summarizes the storage footprint and representative DuckDB query performance of the processed OpenFDA dataset. The original compressed JSON files occupied 112.85~GiB, while the normalized Parquet datasets required 168.68~GiB and the DuckDB database an additional 9.20~GiB. In comparison, the PostgreSQL database occupied approximately 477~GiB. The Parquet--DuckDB architecture therefore required substantially less storage than the PostgreSQL database while preserving SQL-based analytical access. Across five executions following one warm-up run, all six representative DuckDB queries completed in under one second, with median runtimes ranging from 0.181~s to 0.892~s. These findings demonstrate storage-efficient data organization relative to the PostgreSQL implementation and efficient analytical querying over tens of millions of reports and more than 100 million normalized drug and reaction rows.

\begin{table}[ht]
\small
\centering
\caption{Storage footprint and representative analytical query runtimes for the processed FAERS dataset using DuckDB.}
\label{tab:storage-query-performance}
\begin{tabular}{@{}p{5.8cm}r@{}}
\toprule
\textbf{Metric} & \textbf{Value} \\
\midrule
Original compressed JSON & 112.85 GiB \\
Normalized event Parquet datasets & 168.68 GiB \\
DuckDB database file & 9.20 GiB \\
PostgreSQL database & $\sim$477 GiB \\
\midrule
Count all reports & 0.187 s \\
Reports grouped by year & 0.181 s \\
Retrieve adalimumab reports & 0.371 s \\
Adalimumab reaction-frequency aggregation & 0.892 s \\
PRR/ROR input counts & 0.686 s \\
Drug--reaction join & 0.723 s \\
\bottomrule
\end{tabular}
\end{table}

\subsection{Candidate Signal Funnel}

The candidate signal pool varied substantially across the three
cohorts (Table~\ref{tab:funnel}). Myeloma had the largest
drug--reaction search space (428,910 pairs), followed by lymphoma
(352,912) and leukemia (252,110). Applying the Stage~1
disproportionality criteria identified 3,458 signals in myeloma,
2,452 in lymphoma, and 1,474 in leukemia. Subsequent SOC-level
filtering retained 2,428, 1,754, and 1,041 candidate signals,
respectively, for deterministic evidence profiling in Stage~2
and agentic investigation in Stage~3.

\begin{table}[h]
\small
\centering
\begin{tabular}{lccc}
\toprule
& \textbf{Myeloma} & \textbf{Leukemia} & \textbf{Lymphoma} \\
\midrule
Cohort drugs & 17 & 10 & 14 \\
Cohort exposure reports & 492{,}236 & 39{,}323 & 81{,}884 \\
Drug--reaction search space & 428{,}910 & 252{,}110 & 352{,}912 \\
Stage~1 signals & 3{,}458 & 1{,}474 & 2{,}452 \\
Final candidate signals & 2{,}428 & 1{,}041 & 1{,}754 \\
\bottomrule
\end{tabular}
\caption{Candidate signal selection across three hematologic
malignancy cohorts after report deduplication. The table
summarizes cohort exposure reports, drug--reaction search spaces,
Stage~1 signals, and final candidates retained after SOC-level
filtering for subsequent investigation.}
\label{tab:funnel}
\end{table}

\subsection{Agentic Investigation Reliability and External Evidence Assessment}

Table~\ref{tab:agentic-investigation} summarizes the reliability
and external evidence assessment outcomes of the agentic framework
across the three hematologic malignancy cohorts. Of 5,223 candidate
signals, 5,220 (99.9\%) completed investigation and passed automated
validation, demonstrating high workflow reliability across cohorts
of different sizes. Complete statement-level validation ranged from
90.0\% in lymphoma to 94.3\% in myeloma, indicating that successful
investigation completion does not necessarily imply that every
individual finding satisfies the evidence-grounding and consistency
requirements.

External scientific evidence supported 41.3\%, 43.5\%, and 43.3\%
of core drug--reaction associations in myeloma, leukemia, and
lymphoma, respectively. Despite differences in cohort size and
treatment characteristics, support rates were remarkably consistent,
varying by only 2.2 percentage points. More than half of the
associations in each cohort were classified as NOT\_EVALUABLE,
whereas NOT\_FOUND assessments remained uncommon (0.2--1.0\%).
This pattern suggests that the main challenge was not necessarily
the absence of relevant scientific literature, but the limited
specificity of available evidence for evaluating individual
drug--reaction associations. The somewhat higher NOT\_VALIDATED
rates in leukemia and lymphoma further indicate opportunities
to improve evidence-grounded generation and automated correction.

Together, these findings demonstrate the feasibility of extending
large-scale statistical signal detection into systematic agentic
investigation. By integrating multidimensional FAERS analyses
with external biomedical evidence, the framework distinguishes
associations with relevant scientific support from those requiring
further investigation, providing a more informative basis for
subsequent pharmacovigilance review.

\begin{table*}[ht]
\centering
\small
\caption{Agentic investigation reliability and external evidence
assessment of core drug--reaction associations using GPT-6-Luna
across three hematologic malignancy cohorts. Validation refers
to automated structural and evidence-grounding checks.}
\label{tab:agentic-investigation}
\begin{tabular}{lccc}
\toprule
\textbf{Metric} &
\textbf{Myeloma} & \textbf{Leukemia} & \textbf{Lymphoma} \\
\midrule
\multicolumn{4}{l}{\textit{Investigation Reliability}} \\
\midrule
Evaluated and validated investigations
& 2,428 (100\%) & 1,041 (100\%) & 1,751 (99.8\%) \\
All statements validated
& 2,290 (94.3\%) & 953 (91.5\%) & 1,576 (90.0\%) \\
\midrule
\multicolumn{4}{l}{\textit{Core Drug--Reaction Association Assessment}} \\
\midrule
Supported
& 1,003 (41.3\%) & 453 (43.5\%) & 759 (43.3\%) \\
Not evaluable
& 1,379 (56.8\%) & 568 (54.6\%) & 960 (54.8\%) \\
Not found
& 24 (1.0\%) & 2 (0.2\%) & 6 (0.3\%) \\
Not validated
& 22 (0.9\%) & 18 (1.7\%) & 26 (1.5\%) \\
\bottomrule
\end{tabular}
\end{table*}

\subsection{External Evidence Support Across Analytical Dimensions}

Table~\ref{tab:external-tool-support} presents the distribution
of external scientific evidence support across the six
analytical dimensions. Support varied substantially by
component but followed similar patterns across the three
cohorts. Known safety information received the highest
support (27.3--31.5\%), followed by disease context
(20.0--25.4\%) and patient severity (15.4--19.9\%).
In contrast, temporal reporting, drug-class consistency,
and comedication patterns received considerably less
support, each remaining below 4\% across cohorts.

These differences highlight the importance of investigating
drug--reaction associations beyond statistical disproportionality.
Published studies and clinical trials frequently provide
information on adverse events, disease characteristics,
and clinical outcomes, but may not capture the longitudinal
reporting patterns, therapeutic-class comparisons, or
case--non-case comedication distributions observed in FAERS.
By integrating these complementary evidence dimensions,
the framework provides a broader characterization of
drug--reaction associations while identifying areas where
external scientific evidence remains insufficient.

At the aggregate level, 11.6--13.2\% of individual tool
assessments received external support, whereas 42.4--46.2\%
of signals had at least one supported component. Lymphoma
showed the highest signal-level coverage (46.2\%), while
leukemia had the highest proportion of supported component
assessments (13.2\%). These findings demonstrate the value
of component-level investigation in distinguishing the
breadth and nature of external evidence associated with
individual signals. Rather than relying solely on statistical
signal strength or a single overall support judgment, the
framework provides a multidimensional, evidence-grounded
assessment that can guide further pharmacovigilance review.

\begin{table*}[ht]
\centering
\small
\caption{External scientific evidence support for the six
deterministic evidence components across three hematologic
malignancy cohorts using GPT-6-Luna. Values indicate the number
and percentage of candidate signals with a supported assessment
for each component.}
\label{tab:external-tool-support}
\begin{tabular}{lccc}
\toprule
\textbf{Evidence Component} &
\textbf{Myeloma} & \textbf{Leukemia} & \textbf{Lymphoma} \\
\midrule
Temporal reporting
& 4 (0.2\%) & 0 (0.0\%) & 11 (0.6\%) \\
Drug-class consistency
& 82 (3.4\%) & 22 (2.1\%) & 51 (2.9\%) \\
Disease context
& 517 (21.3\%) & 264 (25.4\%) & 351 (20.0\%) \\
Comedications
& 43 (1.8\%) & 13 (1.2\%) & 18 (1.0\%) \\
Patient severity
& 374 (15.4\%) & 207 (19.9\%) & 308 (17.6\%) \\
Known safety
& 664 (27.3\%) & 321 (30.8\%) & 552 (31.5\%) \\
\midrule
Supported components (all assessments)
& 1,684/14,568 (11.6\%)
& 827/6,246 (13.2\%)
& 1,291/10,506 (12.3\%) \\
\midrule
Signals with $\geq$1 supported component
& 1,034 (42.6\%)
& 441 (42.4\%)
& 809 (46.2\%) \\
\bottomrule
\end{tabular}
\end{table*}

\subsection{Cross-Model Consistency and Reliability}
To assess the robustness of the agentic investigation framework
across different language models, we evaluated GPT-6-Luna,
Qwen3.5-9B, and Qwen3.5-4B on the same 100 candidate signals.
All three models completed the investigations and passed
signal-level automated validation. However, complete
statement-level validation differed substantially, reaching
94\% for GPT-6-Luna compared with 35\% and 44\% for
Qwen3.5-9B and Qwen3.5-4B, respectively.

Core drug--reaction assessments showed relatively strong
cross-model consistency. Compared with GPT-6-Luna, Qwen3.5-9B
achieved 83.5\% agreement ($\kappa=0.67$), while Qwen3.5-4B
achieved 76.4\% ($\kappa=0.51$), considering only assessments
validated by both models. In contrast, agreement was weaker
at the individual evidence-component level
($\kappa=0.34$--$0.37$). Qwen3.5-9B assigned SUPPORTED to
152 of 600 components, compared with 74 for GPT-6-Luna,
whereas Qwen3.5-4B supported only 29. This divergence
indicates that detailed contextual evidence assessment is
more sensitive to model selection than core association
assessment.

GPT-6-Luna also required fewer LLM calls and tokens per
investigation, suggesting greater efficiency under the
evaluated workflow. Overall, these findings demonstrate
that the framework supports investigations across multiple
language models, while highlighting the importance of
model selection and evidence-grounding validation for
reliable component-level assessment.

\begin{table}[ht]
\centering
\footnotesize
\caption{Cross-model comparison of agentic investigation
reliability, external evidence assessment, and agreement
on the same 100 candidate signals. Agreement and Cohen's
$\kappa$ are calculated against GPT-6-Luna using only
assessments validated by both models.}
\label{tab:model-comparison}
\begin{tabular}{lp{0.9cm}p{1cm}p{1cm}}
\toprule
\textbf{Metric} &
\textbf{GPT-6-Luna} &
\textbf{Qwen3.5-9B} &
\textbf{Qwen3.5-4B} \\
\midrule
Investigations validated & 100 & 100 & 100 \\
All statements validated & 94 & 35 & 44 \\
\midrule
Core associations supported & 44 & 41 & 34 \\
Core assessments not validated & 0 & 15 & 11 \\
Tool components supported (of 600) & 74 & 152 & 29 \\
Tool components not validated & 3 & 102 & 58 \\
\midrule
Signals with $\geq$1 supported component & 46 & 55 & 23 \\
Signals with $\geq$2 supported components & 22 & 46 & 5 \\
Signals with $\geq$3 supported components & 5 & 31 & 1 \\
\midrule
Core agreement with GPT-6-Luna & --- & 83.5\% & 76.4\% \\
Core Cohen's $\kappa$ & --- & 0.67 & 0.51 \\
Component agreement with GPT-6-Luna & --- & 76.5\% & 88.5\% \\
Component Cohen's $\kappa$ & --- & 0.37 & 0.34 \\
\midrule
Mean LLM calls per signal & 2.5 & 3.2 & 3.1 \\
Mean tokens per signal & 11,200 & 15,300 & 14,400 \\
\bottomrule
\end{tabular}
\end{table}

\subsection{Added Value Beyond Disproportionality Analysis}

To assess whether agentic investigation provides complementary
information beyond statistical signal strength, we examined
the relationship between Stage~1 $\mathrm{EBGM}_{05}$ estimates
and Stage~3 external evidence assessments
(Table~\ref{tab:addedvalue}). Core association support varied
across $\mathrm{EBGM}_{05}$ quartiles without a consistent
increasing trend. Similarly, the number of externally
supported tool components showed negligible correlations
with $\mathrm{EBGM}_{05}$ across cohorts
(Spearman $|\rho| \leq 0.07$). In contrast, case counts
exhibited moderate positive correlations with the breadth
of external support ($\rho = 0.43$--$0.53$), suggesting
that reporting volume may be associated with the availability
of relevant scientific evidence.

Notably, 535 signals in the lowest $\mathrm{EBGM}_{05}$
quartile received external support, while only 8--10\%
of supported core associations appeared among the highest
10\% of signals ranked by $\mathrm{EBGM}_{05}$.
These findings indicate that disproportionality strength
alone does not adequately characterize the extent of
available external scientific support. By integrating
multidimensional FAERS findings with biomedical literature
and clinical-trial evidence, the agentic framework provides
complementary contextual information for systematic
pharmacovigilance investigation.

\begin{table*}[ht]
\centering
\small
\caption{Relationship between Stage~1 disproportionality
strength and Stage~3 external scientific evidence support
across three hematologic malignancy cohorts.
$\rho$ denotes Spearman's rank correlation coefficient.
External support reflects agent-generated assessments.}
\label{tab:addedvalue}
\begin{tabular}{lccc}
\toprule
\textbf{Metric} &
\textbf{Myeloma} & \textbf{Leukemia} & \textbf{Lymphoma} \\
\midrule
Core support, top $\mathrm{EBGM}_{05}$ quartile
& 36.3\% & 35.9\% & 47.0\% \\
Core support, bottom $\mathrm{EBGM}_{05}$ quartile
& 39.8\% & 49.2\% & 38.9\% \\
\midrule
$\rho$ ($\mathrm{EBGM}_{05}$, supported components)
& $-0.005$ & $-0.07$ & $0.07$ \\
$\rho$ (case count, supported components)
& $0.43$ & $0.53$ & $0.43$ \\
\midrule
Bottom-quartile signals with core support
& 239 & 127 & 169 \\
Supported core associations in top 10\% $\mathrm{EBGM}_{05}$
& 9\% & 8\% & 10\% \\
\bottomrule
\end{tabular}
\end{table*}

\subsection{Computational Performance and Scalability}

Table~\ref{tab:computational-performance} summarizes the
computational efficiency and resource requirements of the
three-stage framework. Stage~1 completed within 41~s
with relatively modest memory usage (7.3--9.0~GiB),
while Stage~2 required greater memory resources
(up to 65.4~GiB) for parallel evidence profiling.
Stage~3 represented the main processing-time bottleneck,
with mean investigation times of 31.9--48.8~s per signal.
However, parallel execution enabled complete cohort-level
investigations within approximately 8--19~min.
LLM usage remained consistent across cohorts, averaging
2.5--2.7 calls per signal. These findings demonstrate
the feasibility of scaling deterministic analysis and
agentic investigation through parallel execution,
while identifying memory consumption and external
investigation latency as key resource considerations.

\begin{table*}[ht]
\centering
\small
\caption{Computational performance of the three-stage framework
across the myeloma, leukemia, and lymphoma cohorts.
Peak RAM is measured using proportional set size (PSS).
Stage~3 uses GPT-6-Luna with parallel execution.}
\label{tab:computational-performance}
\begin{tabular}{llccc}
\toprule
\textbf{Stage} & \textbf{Metric} &
\textbf{Myeloma} & \textbf{Leukemia} & \textbf{Lymphoma} \\
\midrule
\multirow{2}{*}{Stage 1: Signal detection}
& Execution time & 40.8 s & 23.0 s & 28.3 s \\
& Peak RAM & 9.0 GiB & 8.7 GiB & 7.3 GiB \\
\midrule
\multirow{3}{*}{Stage 2: Six tools}
& Execution time & 121.3 s & 10.9 s & 31.0 s \\
& Peak RAM & 65.4 GiB & 60.9 GiB & 14.7 GiB \\
& Time per signal & 1.60 s & 0.34 s & 0.57 s \\
\midrule
\multirow{4}{*}{Stage 3: Agentic investigation}
& Wall-clock time & $\sim$19 min & $\sim$8 min & $\sim$13 min \\
& LLM calls per signal (mean) & 2.5 & 2.7 & 2.6 \\
& Tokens per signal (mean) & 11,300 & 11,800 & 11,800 \\
& Time per signal (mean) & 31.9 s & 48.8 s & 40.9 s \\
\bottomrule
\end{tabular}
\end{table*}

\section{Conclusion}
This study presented a scalable framework combining
deterministic pharmacovigilance analysis with agentic
scientific investigation beyond conventional disproportionality
screening. Using approximately 20.7 million FAERS reports,
the framework integrates statistical signal detection,
six-dimensional evidence profiling, and a two-agent LLM
workflow for structured interpretation and external evidence
assessment. Deterministic validation and targeted
self-correction support evidence traceability and
reproducibility. Across three hematologic malignancy cohorts,
5,220 of 5,223 candidate signals (99.9\%) completed
investigation and passed automated validation. External scientific evidence supported 41.3--43.5\% of
core associations, while 42.4--46.2\% of signals received
support for at least one contextual component. Support
varied across analytical dimensions and showed little
association with $\mathrm{EBGM}_{05}$, highlighting
information not captured by disproportionality strength
alone. Cross-model comparisons revealed greater consistency
in core association assessments than in individual evidence
components. Overall, the framework demonstrates the
feasibility of scalable, evidence-grounded agentic
investigation, providing richer scientific context and
identifying evidence gaps to support subsequent
pharmacovigilance review.

\section*{Acknowledgment}
This work was supported by funding from the Kansas Water Institute at Kansas State University.

This work used the Delta and DeltaAI resources at the National Center for Supercomputing Applications (NCSA) through ACCESS allocation CIS261516. ACCESS is supported by the U.S. National Science Foundation under Grants No. 2138259, 2138286, 2138307, 2137603, and 2138296.
 
\bibliographystyle{IEEEtran}

\bibliography{references}

@misc{openFDA,
  author       = {{U.S. Food and Drug Administration}},
  title        = {{openFDA Drug Adverse Event API}},
  howpublished = {\url{https://open.fda.gov/apis/drug/event/}},
  note         = {Accessed: Aug. 21, 2026}
}

@article{har13,
  author  = {Harpaz, R. and DuMouchel, W. and LePendu, P. and Bauer-Mehren, A. and Ryan, P. B. and Shah, N. H.},
  title   = {Performance of Pharmacovigilance Signal Detection Algorithms for the {FDA} Adverse Event Reporting System},
  journal = {Clin. Pharmacol. Ther.},
  volume  = {93},
  year    = {2013},
  month   = feb,
  doi     = {10.1038/clpt.2013.24}
}

@article{har13b,
  author  = {Harpaz, R. and others},
  title   = {Combing signals from spontaneous reports and electronic health records for detection of adverse drug reactions},
  journal = {J. Am. Med. Inform. Assoc.},
  volume  = {20},
  number  = {3},
  pages   = {413--419},
  year    = {2013},
  month   = may,
  doi     = {10.1136/amiajnl-2012-000930}
}

@article{har14,
  author  = {Harpaz, R. and others},
  title   = {A time-indexed reference standard of adverse drug reactions},
  journal = {Sci. Data},
  volume  = {1},
  year    = {2014},
  month   = nov,
  doi     = {10.1038/sdata.2014.43}
}

@article{cut24,
  author  = {Cutroneo, P. and others},
  title   = {Conducting and interpreting disproportionality analyses derived from spontaneous reporting systems},
  journal = {Front. Drug Saf. Regul.},
  volume  = {3},
  year    = {2024},
  month   = jan,
  doi     = {10.3389/fdsfr.2023.1323057}
}

@article{fus24b,
  author  = {Fusaroli, M. and others},
  title   = {The {REporting} of A Disproportionality analysis for drUg Safety signal detection using individual case safety reports in {PharmacoVigilance} ({READUS-PV}): Explanation and Elaboration},
  journal = {Drug Saf.},
  volume  = {47},
  pages   = {585--599},
  year    = {2024},
  month   = may,
  doi     = {10.1007/s40264-024-01423-7}
}

@article{fus24c,
  author  = {Fusaroli, M. and others},
  title   = {The Reporting of a Disproportionality Analysis for Drug Safety Signal Detection Using Individual Case Safety Reports in {PharmacoVigilance} ({READUS-PV}): Development and Statement},
  journal = {Drug Saf.},
  volume  = {47},
  pages   = {575--584},
  year    = {2024},
  month   = may,
  doi     = {10.1007/s40264-024-01421-9}
}

@article{ban16,
  author  = {Banda, J. and Evans, L. and Vanguri, R. and Tatonetti, N. P. and Ryan, P. and Shah, N.},
  title   = {A curated and standardized adverse drug event resource to accelerate drug safety research},
  journal = {Sci. Data},
  volume  = {3},
  year    = {2016},
  month   = may,
  doi     = {10.1038/sdata.2016.26}
}

@article{kha22,
  author  = {Khaleel, M. A. and Khan, A. and Ghadzi, S. M. and Adnan, A. and Abdallah, Q. M. A.},
  title   = {A Standardized Dataset of a Spontaneous Adverse Event Reporting System},
  journal = {Healthcare},
  volume  = {10},
  year    = {2022},
  month   = feb,
  doi     = {10.3390/healthcare10030420}
}

@article{xu14,
  author  = {Xu, R. and Wang, Q.},
  title   = {Large-scale combining signals from both biomedical literature and the {FDA} Adverse Event Reporting System ({FAERS}) to improve post-marketing drug safety signal detection},
  journal = {BMC Bioinformatics},
  volume  = {15},
  pages   = {17},
  year    = {2014},
  month   = jan,
  doi     = {10.1186/1471-2105-15-17}
}

@article{xia18,
  author  = {Xiao, C. and Li, Y. and Baytas, I. M. and Zhou, J. and Wang, F.},
  title   = {An {MCEM} Framework for Drug Safety Signal Detection and Combination from Heterogeneous Real World Evidence},
  journal = {Sci. Rep.},
  volume  = {8},
  year    = {2018},
  month   = jan,
  doi     = {10.1038/s41598-018-19979-7}
}

@article{mar26,
  author  = {Mart{\'i}nez-Cadena, J. A. and Garza-Villafuerte, V.},
  title   = {Quarterly persistence as a signal prioritization framework in {FAERS}: an analysis of the 2025 public-use releases},
  journal = {Naunyn Schmiedebergs Arch. Pharmacol.},
  year    = {2026},
  month   = jun,
  doi     = {10.1007/s00210-026-05505-4}
}

@article{yu20,
  author  = {Yu, Y. and others},
  title   = {Detecting and Filtering Immune-Related Adverse Events Signal Based on Text Mining and Observational Health Data Sciences and Informatics Common Data Model: Framework Development Study},
  journal = {JMIR Med. Inform.},
  volume  = {8},
  year    = {2020},
  month   = jun,
  doi     = {10.2196/17353}
}

@article{boy17,
  author  = {Boyce, R. and others},
  title   = {Large-scale adverse effects related to treatment evidence standardization ({LAERTES}): an open scalable system for linking pharmacovigilance evidence sources with clinical data},
  journal = {J. Biomed. Semantics},
  volume  = {8},
  year    = {2017},
  month   = mar,
  doi     = {10.1186/s13326-017-0115-3}
}

@article{eva01,
  author  = {Evans, S. J. W. and Waller, P. C. and Davis, S.},
  title   = {Use of proportional reporting ratios (PRRs) for signal
             generation from spontaneous adverse drug reaction reports},
  journal = {Pharmacoepidemiology and Drug Safety},
  volume  = {10},
  number  = {6},
  pages   = {483--486},
  year    = {2001},
  doi     = {10.1002/pds.677}
}

@article{vpb02,
  author  = {van Puijenbroek, E. P. and Bate, A. and Leufkens, H. G. M.
             and Lindquist, M. and Orre, R. and Egberts, A. C. G.},
  title   = {A comparison of measures of disproportionality for signal
             detection in spontaneous reporting systems for adverse drug
             reactions},
  journal = {Pharmacoepidemiology and Drug Safety},
  volume  = {11},
  number  = {1},
  pages   = {3--10},
  year    = {2002},
  doi     = {10.1002/pds.668}
}

@article{sza02,
  author  = {Szarfman, A. and Machado, S. G. and O'Neill, R. T.},
  title   = {Use of Screening Algorithms and Computer Systems to
             Efficiently Signal Higher-Than-Expected Combinations of Drugs
             and Events in the {US} {FDA}'s Spontaneous Reports Database},
  journal = {Drug Safety},
  volume  = {25},
  number  = {6},
  pages   = {381--392},
  year    = {2002},
  doi     = {10.2165/00002018-200225060-00001}
}

@incollection{Higgins2024,
  author    = {Higgins, Julian P. T. and Li, Tianjing and Deeks, Jonathan J.},
  title     = {Chapter 6: Choosing Effect Measures and Computing Estimates of Effect},
  booktitle = {Cochrane Handbook for Systematic Reviews of Interventions},
  editor    = {Higgins, Julian P. T. and Thomas, James and Chandler, Jacqueline
               and Cumpston, Miranda and Li, Tianjing and Page, Matthew J.
               and Welch, Vivian A.},
  edition   = {Version 6.5},
  publisher = {Cochrane},
  year      = {2024},
  note      = {Updated August 2024},
  url       = {https://www.cochrane.org/handbook}
}

@article{dumouchel1999bayesian,
  title={Bayesian data mining in large frequency tables, with an application to the FDA spontaneous reporting system},
  author={DuMouchel, William},
  journal={The American Statistician},
  volume={53},
  number={3},
  pages={177--190},
  year={1999},
  publisher={Taylor \& Francis}
}

@article{xu2021data,
  title={Data mining methodology for response to hypertension symptomology—application to COVID-19-related pharmacovigilance},
  author={Xu, Xuan and Kawakami, Jessica and Millagaha Gedara, Nuwan Indika and Riviere, Jim E and Meyer, Emma and Wyckoff, Gerald J and Jaberi-Douraki, Majid},
  journal={Elife},
  volume={10},
  pages={e70734},
  year={2021},
  publisher={eLife Sciences Publications, Ltd}
}

@inproceedings{sholehrasa2025predictive,
  title={Predictive modeling and explainable ai for veterinary safety profiles, residue assessment, and health outcomes using real-world data and physicochemical properties},
  author={Sholehrasa, Hossein and Xu, Xuan and Caragea, Doina and Riviere, Jim E and Jaberi-Douraki, Majid},
  booktitle={2025 IEEE International Conference on Big Data (BigData)},
  pages={2043--2052},
  year={2025},
  organization={IEEE}
}

@article{golmohammadi2025comprehensive,
  title={Comprehensive assessment of adverse event profiles associated with bispecific antibodies in multiple myeloma},
  author={Golmohammadi, Mobina and Raza, Shahzad and Albayyadhi, Maram and Sholehrasa, Hossein and Khouri, Jack and Williams, Louis and Hansen, Doris K and Moradi, Azam and Xu, Xuan and Albliwi, Moath and others},
  journal={Blood Cancer Journal},
  volume={15},
  number={1},
  pages={130},
  year={2025},
  publisher={Nature Publishing Group UK London}
}

@article{has15,
  author  = {Hashiguchi, M. and Imai, S. and Uehara, K. and Maruyama, J. and Shimizu, M. and Mochizuki, M.},
  title   = {Factors Affecting the Timing of Signal Detection of Adverse Drug Reactions},
  journal = {PLOS ONE},
  volume  = {10},
  year    = {2015},
  month   = dec,
  doi     = {10.1371/journal.pone.0144263}
}

@article{tri18,
  author  = {Trinh, N. T. H. and Sol{\'e}, E. and Benkebil, M.},
  title   = {Benefits of Combining Change-Point Analysis with Disproportionality Analysis in Pharmacovigilance Signal Detection},
  journal = {Pharmacoepidemiology and Drug Safety},
  volume  = {28},
  pages   = {370--376},
  year    = {2018},
  month   = jul,
  doi     = {10.1002/pds.4613}
}

@article{ampadi2026automated,
  title={Automated Extraction of Pharmacokinetic Parameters from Structured XML Scientific Articles: Enhancing Data Accessibility at Scale},
  author={Ampadi Ramachandran, Remya and Tell, Lisa A and Rai, Sidharth and Millagaha Gedara, Nuwan and Sholehrasa, Hossein and Riviere, Jim E and Jaberi-Douraki, Majid},
  journal={arXiv e-prints},
  pages={arXiv--2604},
  year={2026}
}
\end{document}